\documentclass{astlb}

\usepackage[T2A]{fontenc}
\usepackage[utf8]{inputenc}

\usepackage{lscape}
\usepackage{xspace} 
\usepackage{url}
\usepackage{amsmath}

\usepackage{graphicx}	
\usepackage{amssymb}

\newcommand{\xmm}{XMM-{Newton}}
\newcommand{\ka}{$K\alpha$}

\def\lum{erg\,s$^{-1}$}

\newcommand{\chan}{Chandra}

\def\phflux{ph\,cm$^{-2}$\,s$^{-1}$}

\def\flux{erg s$^{-1}$ cm$^{-2}$}

\begin{document}

\journalinfo{(2026)}{52}{10}{519}[529]

\title{Detection of a Hot X-ray Halo around the Arches Star Cluster}

\author{
Roman Krivonos\address{1}\email{krivonos@cosmos.ru},
Alexey Vikhlinin\address{2},
Andrei Bykov\address{3},\\
Danir  Badmaev\address{3},
Maria Kalyashova\address{3},
Andrey Mukhin\address{1}
and Sergey Sazonov\address{1} 
\addresstext{1}{\it Space Research Institute, Russian Academy of Sciences, Moscow, 117997 Russia}
\addresstext{2}{\it Center for Astrophysics $|$ Harvard \& Smithsonian, 60 Garden St, Cambridge, MA, USA}
\addresstext{3}{\it Ioffe Institute, Politekhnicheskaya str., 26, St. Petersburg, 194021, Russia}
}

\shortauthor{Krivonos et al.}

\shorttitle{Detection of a hot X-ray halo}

\submitted{01.09.2026 \\
Revised 16.09.2026; Accepted 29.09.2026}

\begin{abstract}
It has become possible to study the non-thermal emission from the Arches star cluster at the
Galactic center after a significant reduction in the reflected emission from the nearby molecular cloud.
Recently, evidence has been obtained for the presence of a hard component in the cluster spectrum that can
presumably result from the synchrotron emission or inverse Compton scattering of relativistic electrons or
be produced by the hot-plasma emission from massive cluster stars. Using deep Chandra observations, we
have studied the vicinity around the Arches to confirm the non-thermal emission. We have found that an
extended emission is observed in the 4$-$8~keV energy band at distances of $10''-15''$ from the cluster center,
which cannot be explained by the emission of known central bright sources. A spatial analysis has shown
that the presence of a relatively compact extended component with a characteristic size of about 0.5 pc is
required to describe the surface X-ray brightness of the Arches region. The X-ray spectrum of this diffuse
emission is well described by the emission of an optically thin plasma with a temperature of 5$-$6 keV. The
presence of such a plasma is also traced in the cluster itself. Thus, we conclude that there is a halo of
hot plasma around the Arches cluster formed by intense winds from massive stars. The halo luminosity is
estimated to be $(5.7 \pm 0.4) \times 10^{33}$\lum\ in the 2$-$10~keV energy band. No non-thermal component that
is expected as a result of the collision between stellar winds has been detected in the X-ray spectrum of the
Arches. However, to obtain stringent constraints, it is necessary to refine the spectral shape of the cluster
emission at energies above 10~keV.


\end{abstract}

\section{Introduction}

The acceleration of cosmic rays (CRs) in the Galaxy, up to PeV energies or higher, is one of the most important problems in high-energy astrophysics. The remnants of supernovae, whose shocks are able to efficiently accelerate particles through the first-order Fermi acceleration mechanism, had been considered for a long time as the main candidates for CR accelerators. However, the detection of a very-high-energy gamma-ray emission from young massive star clusters \citep{2019NatAs...3..561A}  showed that the acceleration of Galactic CRs could occur in compact star clusters. Such systems contain a lot of massive stars whose intense winds collide with one another to produce strong shocks, causing the plasma to be heated to high temperatures ($>10^6$ K). Relativistic particles \citep{1993ApJ...402..271E,1995Ap&SS.224..367S}, which can be accelerated through the first-order Fermi acceleration \citep{1983RPPh...46..973D}, are also observed in star clusters. Thus, star clusters have become potential candidates for CR accelerators, especially when the most massive stars produce core-collapse supernovae whose ejecta collide with the cluster wind \citep[see, e.g.,][]{2014A&ARv..22...77B}. 

There are three well-known stars clusters at the Galactic center (GC): the young central cluster \citep[YCC,][]{1991ApJ...382L..19K} that is part of the central star cluster (CSC), the Arches cluster \citep{1995AJ....109.1676N}, and the Quintuplet cluster \citep[][]{1990ApJ...351...83N}. The age of these stars clusters is thought to be several million years.

X-ray observations of the rich young massive star clusters Westerlund 1 and 2 \citep{2006ApJ...650..203M,2019ApJS..244...28T,2020Ap&SS.365....6K} have revealed an extended X-ray emission. The detection of a very-high-energy (up to 100 TeV) gamma-ray emission with Cherenkov telescopes can be accompanied by a non-thermal synchrotron X-ray emission of very-high-energy electrons accelerated in these systems. Evidence for the presence of a non-thermal X-ray emission has been found in the spectra of the rich star cluster RMC 136 \citet{2022A&A...661A..37S} located in the Large Magellanic Cloud and the spectra of the Galactic compact massive star clusters Westerlund 1 \citep{2006ApJ...650..203M}, Westerlund 2 \citep{2023MNRAS.525.1553B}, and Arches \citep{2025AstL...51..476K}, to which this paper is devoted. Detecting or constraining the non-thermal X-ray emission components will allow the
possible contributions of the hadronic and leptonic mechanisms to the observed high-energy gamma-ray emission to be separated.

The Arches young massive star cluster is located approximately at 25 pc from the Galactic center \citep{1996ApJ...461..750C,1998Natur.394..448S}. The
cluster has a compact core with a radius of about $9''$ \citep[${\sim}$0.35 pc at a distance of 8 kpc,][]{1999ApJ...525..750F} 
with a mean density of ${\sim}3 \times 10^{5}~M_{\odot}$~pc$^{-3}$ \citep{2002ApJ...581..258F} that contains more than 160 O-type stars.
There are 13 Wolf$-$Rayet stars in the cluster  \citep{2019A&A...623A..84C}.

The Arches cluster has been studied fairly well in X-rays \citep[for a review, see][]{2025AstL...51..476K}. In this paper, we study the extended X-ray emission from the immediate vicinity of the cluster to confirm the presence of a non-thermal emission component and to search for evidence of CR acceleration. It should be noted that the extended emission from the Arches was detected as early as in the first X-ray observations of this Galactic center region. For instance, \cite{2002ApJ...570..665Y} reported on the extended emission that was discussed in the context of combined shocked stellar winds emerging from the cluster. Long-term X-ray observations of the Arches were carried out in succeeding years. They showed that the non-thermal emission from the molecular cloud with the same name makes a major contribution to the extended emission from the cluster \citep{2006MNRAS.371...38W,2007PASJ...59S.229T,2011A&A...530A..38C,2012A&A...546A..88T,2014ApJ...781..107K}. The non-thermal nature of this diffuse emission was determined from the fluorescent Fe {\ka} line of neutral (or weakly ionized) matter at an energy of 6.4 keV and the power-law continuum above 10 keV \citep{2014ApJ...781..107K}. Thus, the study of the Arches star cluster in X-rays was made difficult by the presence of ``contamination'' from the nearby molecular cloud. Owing to the detected long-term variability of the emission from the molecular cloud \citep{Clavel2014,2018ApJ...863...85C}, and its decay after 2015 \citep[see, e.g.,][]{2025A&A...695A..52S} it has become possible to study the intrinsic X-ray emission from the Arches.

Such a study was carried out in \cite{2025AstL...51..476K}, where evidence for the presence of a non-thermal component in the cluster spectrum was
obtained based on {\xmm} and {\chan} data. In this paper, we continue our analysis of the archival observations of the Arches cluster obtained with the
Chandra telescope during the survey of the central part of the Galaxy in 2015–2022. Assuming that the X-ray emission from the surrounding molecular cloud is negligible, we study the extended X-ray emission around the cluster at a distance of several parsecs.

In the paper, we assume that the distance to the Arches cluster is 8.2 kpc \citep[the distance to the Galactic center,][]{2019A&A...625L..10G}; consequently, one arcminute corresponds to a distance of 2.37 pc.

\section{Data analysis}
\label{sec:analysis}

For our study, we used the archival {\chan} observations from 2015 to 2022 made during the X-ray survey of the central molecular zone (CMZ). A detailed description of the observations and the data reduction procedure can be found in \citet{2023Natur.619...41M,2026A&A...707A.270K}; see also
\citet{2009ApJ...692.1033V}. In view of the fact that the goal of this study is to search for a non-thermal high-energy emission from the cluster and because of the difficulty in modeling the low-temperature ($kT\lesssim 0.5$~keV) astrophysical plasma toward the Galactic center, we extracted the X-ray spectra of the cluster and the surrounding region in the range from 2 to 9 keV. Nevertheless, we extract the spectrum of the astrophysical background in the extended range 1–9 keV for a more accurate determination of the absorption column density.

\section{Results}
\label{sec:res}

\subsection{Morphology}
\label{sec:morphology}

\begin{figure}
\includegraphics[width=\columnwidth]{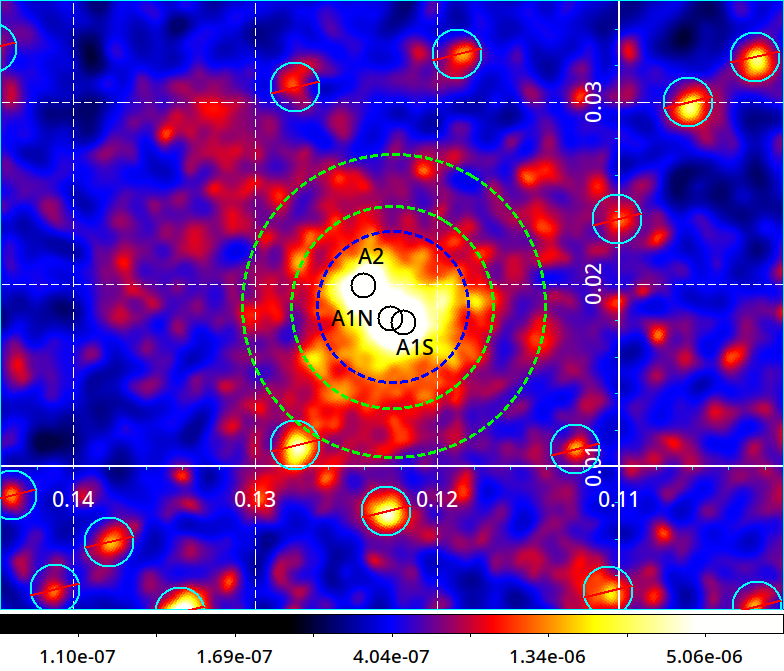}
    \caption{
     X-ray map of the Arches cluster region from the 2015-2022 data in the 4$-$8~keV energy band in units of the count rate. The circular regions with radii of $15''$, $20''$, and $30''$ are marked. The central sources of the cluster are marked by the black circles with a radius of 5 pixels ($2.46''$). The struck-out circles indicate the positions of the point sources excluded from our analysis.}
    \label{fig:halo:map}
\end{figure}

Figure~\ref{fig:halo:map} shows an X-ray map of the Arches cluster region corrected for the exposure and the particle background in the 4$-$8~keV energy band from the Chandra observations in 2015–2022. An extended emission around the cluster is clearly seen in the image. To determine the observed characteristics of this diffuse emission, we performed a spatial modeling of the X-ray image for the cluster region corrected for the instrumental response of the Chandra X-ray mirrors. For this purpose, we used the \texttt{Sherpa} software \citep{2001SPIE.4477...76F, 2024ApJS..274...43S} that enters into the CIAO$-$4.18 package \citep{2006SPIE.6270E..1VF}.

\begin{figure*}
\centerline{\includegraphics[width=0.8\textwidth]{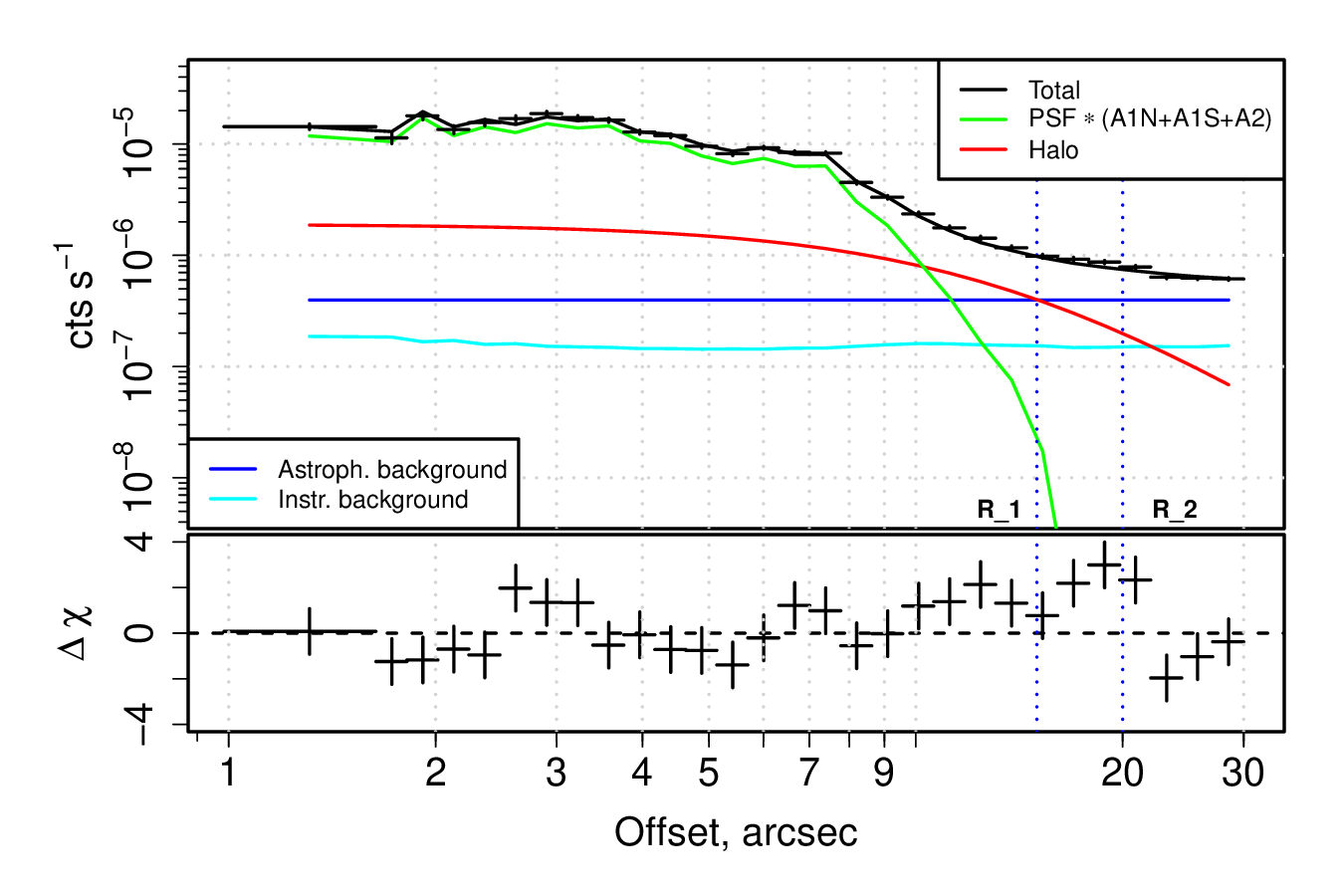}}
    \caption{Radial profile of the Arches cluster region in the 4$-$8~keV energy band (upper panel) with the residuals after the subtraction of the optimal model (lower panel). The solid lines indicate the total surface brightness model and its components: the contribution of the central point sources corrected for the PSF of the telescope (green), the diffuse halo (red), and the astrophysical and instrumental backgrounds (blue and cyan, respectively). $R_1=15''$ and $R_2=20''$ mark the boundaries of the region where the extended emission makes a major contribution.}
    \label{fig:beta}
\end{figure*}

\begin{table}
\centering 
\caption{Best-fit parameters of the spatial model for the X-ray halo of the Arches cluster from the 2015 and 2022 data}
\label{tab:bestfit}
\begin{tabular}{ccccll}
\hline
Comp. & Param. & Units & Value  \\ 
\hline
A2 & flux & $10^{-3}$~cts~s.$^{-1}$ & $3.65 \pm 0.59$ \\ 
A1N & flux & $10^{-3}$~cts~s.$^{-1}$ & $2.89 \pm 0.20$ \\ 
A1S & flux & $10^{-3}$~cts~s.$^{-1}$ & $2.57 \pm 0.22$ \\ 
\hline
$K^{\rm halo}$ & $r_c$ & arcsec & $13.8_{-1.4}^{+5.4}$ \\ 
 & $A_0$ & $10^{-6}$~cts.~s.$^{-1}$ & $1.8\pm0.2$ \\ 
 & $\alpha$ & & $2$ (fixed) \\ 
 & flux$^{a)}$ & $10^{-3}$~cts~s.$^{-1}$ & $3.7\pm0.4$ \\ 
\hline
Bkg & flux & $10^{-7}$~cts~s.$^{-1}$ & $3.97_{-0.70}^{+0.23}$ \\ 

\hline
\hline
 & $C$/dof &  & 12823/11460 \\ 
 & $C$$^{b)}$ &  & $12666 \pm 120$ \\ 
\end{tabular}
\begin{flushleft}
    $^{a)}$  The flux is estimated within $30"$ of the cluster center.\\
    $^{b)}$ The estimate of the statistic \texttt{C-stat} according to \cite{2017AandA...605A..51K}.
\end{flushleft}
\end{table}




{\bf The central part of the cluster.} The first Chandra observations of the Arches region revealed two bright sources in its core: A1 and A2 \citep{2002ApJ...570..665Y}. Later, A1 was separated into two individual sources, A1N and A1S, by \citet{2004ApJ...611..858L} and \citet{2006MNRAS.371...38W}. We model these sources using a two-dimensional Gaussian with a fixed full width at half maximum of one pixel ($0.492''$). We also fixed the coordinates of the sources at their known values from the literature. Thus, the only free parameter for each Gaussian is the amplitude expressed via the total flux (the function \texttt{normgauss2d} in the \texttt{Sherpa} notation). Next, we convolved the source model with the point spread function (PSF) and fitted the free parameters using the maximum likelihood method based on the Poisson statistic \citep[\texttt{C-stat},][]{1979ApJ...228..939C}. The PSF of the telescope for each observation and the corresponding angular offset of the Arches relative to the optical axis was taken from the calibration database.

To measure the astrophysical background at the distances where the contribution from the emission of the central part of the cluster is small, we limited the working region of our fit to the parameters of the model for the shape of the outer halo by a circumference with a radius $R_{\rm fit}=30''$ (${\approx}1.2$~pc).

To estimate the quality of the spatial model fit, we use the analytical approach proposed in \citet{2017AandA...605A..51K}, where the method of estimating the expected statistic \texttt{C-stat} and its uncertainty is presented. If the model agrees with the observational data, then the expected and observed statistics \texttt{C-stat} should agree between each other. Using the set of utilities \texttt{sherpa\_kaastra17}, we estimated the
expected statistic \texttt{C-stat} to be $C=29601 \pm 159$, which disagrees at $12\sigma$ with the observed $C=31485$ at 27960 degrees of freedom (dof). We conclude that the model under consideration does not describe the observed X-ray surface brightness distribution around the cluster. Therefore, to describe the data, the extended component described below was required to be introduced.

{\bf The outer cluster region.} To model the extended emission around the Arches, we used the King function\footnote{In the \texttt{Sherpa} notation, the function is designated as \texttt{beta2d}.} \citep{1962AJ.....67..471K} with a slope $\alpha$:

\begin{equation}
K(r,r_0,\alpha) = A_0 \left(1+\frac{r^{2}}{r_{c}^{2}}\right)^{-\alpha}
\label{eq:king}
\end{equation}
where the parameter $A_0$ specifies the value of the function at the center ($r=0$), $r_c$ is the characteristic size of the core in arcsec, $\alpha$ is the exponent that determines the rate of decrease of the function outside the core, and $r$ is the angular distance from the adopted cluster center (RA=$17^{\rm h}45^{\rm m}50\fs3$, Dec.=$-28\degr49'19\farcs$, epoch J2000) in arcsec. When modeling the outer region of the cluster core, we used the
function $K^{\rm halo}$ with the fixed $\alpha=2$.

Thus, the total model of the cluster surface brightness distribution contains three sources in the cluster core convolved with the averaged PSF of the telescope and the King function $K^{\rm halo}$. The astrophysical background component is represented by a constant function (\texttt{const2d}) with a free normalization. The total model also includes the Chandra instrumental background map. We additionally excluded the circular regions with a radius of 5 pixels ($2.46''$) around the sources A1N/S and A2 from our analysis due to the insufficient quality of the PSF fit.

Adding the King function $K^{\rm halo}$ for modeling the outer cluster region improved the quality of the fit, $C/dof = 12823/11460 = 1.12$, and reduced significantly the residual of the expected and observed statistics, \texttt{C-stat} $C = 12666 \pm 120$ (${\sim}1.3\sigma$), suggesting the presence of an extended halo around the cluster.

Table~\ref{tab:bestfit} presents the best-fit model parameters. Such parameters of the central halo $K^{\rm halo}$ as the core size $r_c$ and the normalization $A_0$ are seen to be determined at a high confidence level.

Figure~\ref{fig:halo:map} shows the radial profile of the Arches cluster with the contribution of its various components. It can be seen from the profile that the total contribution from three bright sources (A1N, A1S, and A2) after the convolution with the PSF is not dominant at distances of $10''-15''$ from the cluster center. We marked the annular region with boundaries $R_1=15''$ and $R_2=20''$, where the extended emission makes a major contribution. The presence of a relatively compact ($r_c{\sim}14''$ or ${\sim}0.5$~pc) component $K^{\rm halo}$ is required to describe the surface
brightness. The total flux from $K^{\rm halo}$ within $R_{\rm fit}$ is about $40\%$ of the total flux from the central cluster sources.

\subsection{Spectral analysis}

We used the Chandra data only for 2022 to perform our spectral analysis. We extracted the spectra from the central part of the cluster with $R<15''$,  where the sources at the cluster center dominate, and from the annulus $15''$ $< R <$ $20''$, where the contribution of the sources is small and the halo $K^{\rm halo}$ makes a noticeable contribution, according to the radial profile.

We subtracted the instrumental background spectrum from the X-ray spectrum and modeled the astrophysical background in the form of a separate
spectral model that was estimated from the annulus $70''$~$< R <$~$130''$, sufficiently far from the cluster center with the removal of the contribution from the point sources. In our spectral modeling of the central part and the halo of the cluster, we fixed the absorption column density at $N_{\rm H} = 17 \times 10^{22}$~cm$^{-2}$ as the most expected one in the CMZ field (Nezabudkin et al. 2026).

{\bf Modeling the astrophysical background.} The astrophysical background around the cluster is a complex combination of the hot-plasma emission
from the Galactic center and the reflected emission from the complex of molecular clouds:
\begin{itemize}
\item The hot-plasma spectrum is characterized by intense emission lines of helium-like and hydrogen-like iron at 6.7 and 6.9 keV \citep{1989Natur.339..603K}. Despite the diffuse morphology of this component, it can, at least partially, be explained by the emission from compact sources—accreting white dwarfs forming the so-called Galactic ridge \citep{2009Natur.458.1142R}.

\item The reflected emission with a characteristic fluorescence line of neutral (or weakly ionized) iron at 6.4 keV presumably results from the
illumination of molecular clouds by the X-ray emission from the central supermassive black hole Sagittarius A* several hundred years ago and other transient sources \citep{2026A&A...707A.270K}.
\end{itemize}

\begin{table}
\centering 
\caption{ Best-fit parameters of the spectral model for the astrophysical background around the Arches cluster from the 2022 data}
\label{tab:bg:2022}
\begin{tabular}{ccccll}
\hline
Parameter & Units & Value  \\ 
\hline
$N_{\rm H}$  & $10^{22}$~cm$^{-2}$ & $8.95_{-0.18}^{+0.33}$ \\ 
\multicolumn{3}{c}{\texttt{vapec}$^{a)}$} \\ 

$kT$ & keV & $1.16_{-0.06}^{+0.11}$ \\
\texttt{S} &  $Z/Z{\odot}$ & $0.5\pm 0.2$ \\
\texttt{Ar} & $Z/Z{\odot}$ & $1.3\pm 0.2$ \\
\texttt{Ca} & $Z/Z{\odot}$ & $1.3\pm 0.4$ \\
\texttt{Fe} & $Z/Z{\odot}$ & $4.33\pm 1.5$ \\
$I_{\rm vapec}$ & $10^{-3}$ & $8.4\pm0.8$ \\

\multicolumn{3}{c}{\texttt{crefl16}} \\ 
$\tau_T$ & & $0.5$ (fixed) \\
$\theta$ & deg. & $-30$ (fixed) \\
$\Gamma$ & & $2$ (fixed) \\
Abundance & $Z/Z{\odot}$ & $0.43\pm 0.03$ \\
$I_{\rm crefl16}$ & $10^{-5}$ & $6.2\pm0.2$ \\

\multicolumn{3}{c}{emission lines} \\ 

$E_{\text{1.85~keV}}$ & keV & $1.85\pm0.01$ \\  
$F_{\text{1.85~keV}}$ & $10^{-5}$~\phflux & $1.12\pm0.12$ \\  
$E_{\text{2.45~keV}}$ & keV & $2.44\pm0.01$ \\  
$F_{\text{2.45~keV}}$ & $10^{-6}$~\phflux & $7.9_{-3.3}^{+1.5}$ \\  
$E_{\text{6.7~keV}}$ & keV & 6.9 (fixed) \\  
$F_{\text{6.7~keV}}$ & $10^{-6}$~\phflux & $3.1\pm0.9$ \\  
$\chi^{2}_{\rm red}$/dof & & 1.16/474\\ 

\hline
\hline
\end{tabular}
\begin{flushleft}
    $^{a)}$ The abundances of the chemical elements \texttt{He}, \texttt{C}, \texttt{N}, \texttt{O}, \texttt{Ne}, \texttt{Mg}, \texttt{Al}, \texttt{Si} and \texttt{Ni} do not affect the model parameter fitting and were fixed at their solar values $Z/Z{\odot}=1$.\\
\end{flushleft}

\end{table}

To model the spectra of the hot plasma and molecular clouds, we used, respectively, the \texttt{APEC} emission model of an optically thin plasma \citep{2001ApJ...556L..91S} with free abundances of chemical elements (\texttt{VAPEC}) and the \texttt{crefl16} X-ray emission model of molecular clouds from \cite{2017MNRAS.468..165C}. The \texttt{crefl16} model describes the spectrum of a homogeneous gas cloud illuminated by a parallel X-ray beam with a photon index $\Gamma$ for the Thomson optical depth of the cloud $\tau_T$ and the cosine of the observing angle $\mu=cos(\theta)$, where $\theta$ is the angle relative to the direction of the primary photons. For the reflected component, we fixed the optical depth $\tau_T=0.5$ \citep{2017MNRAS.468..165C} and the scattering angle $\theta=-30^{\circ}$ \citep{2026A&A...707A.270K}. In addition, to improve the quality of the fit, we added the {\ka} lines of the helium-like elements silicon at ${\sim}1.85$~keV, sulfur at ${\sim}2.45$~keV, and hydrogen-like iron at 6.7 keV to the
spectral model \citep[see, e.g.,][]{2012A&A...546A..88T}.

\begin{figure}
\includegraphics[width=\columnwidth]{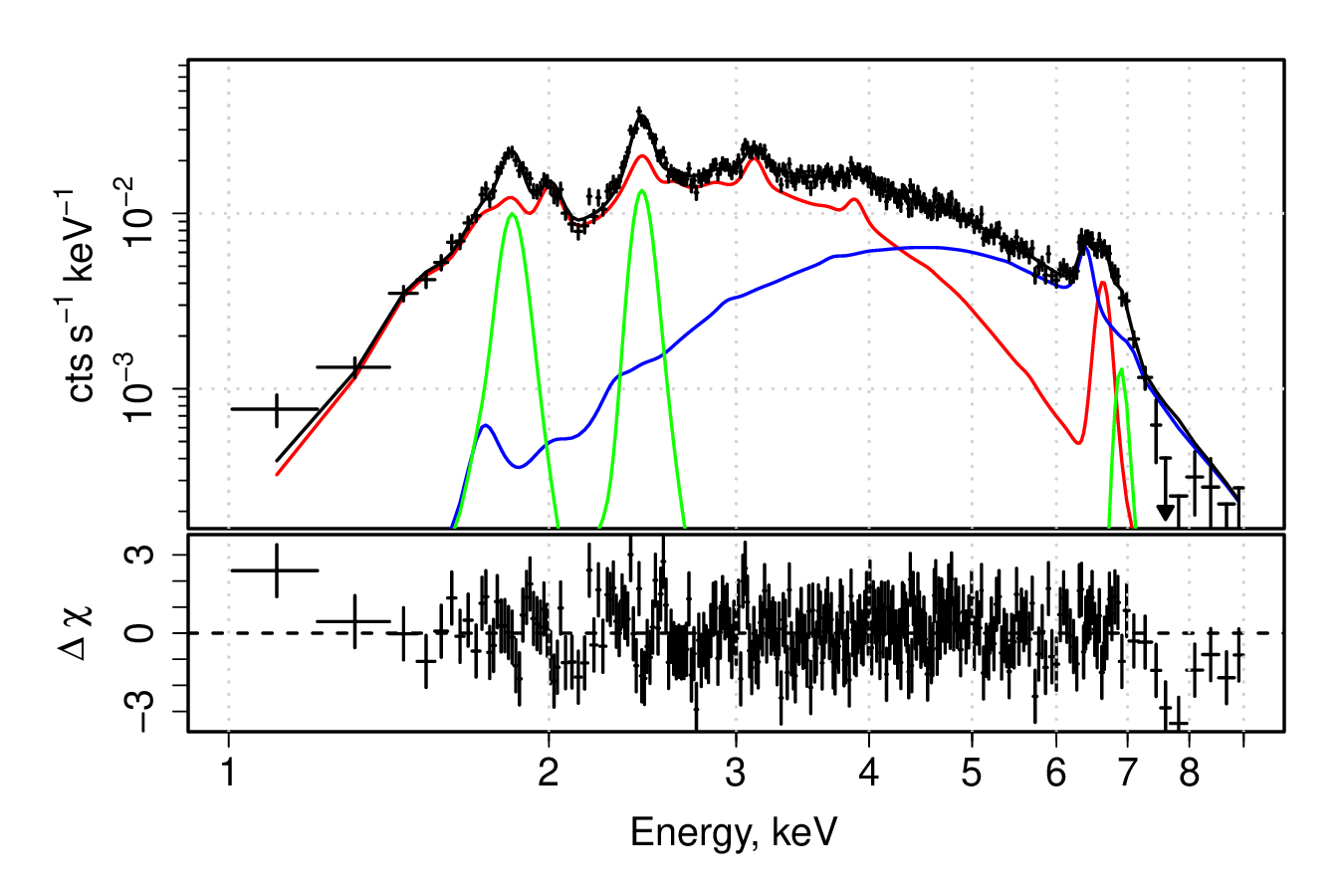}
    \caption{The X-ray spectrum of the astrophysical background extracted from the annulus $70''$ $< R <$ $130''$ from the Arches cluster center minus the point sources. The useful area of the region is 6.38 arcmin$^2$. The red line indicates the thermal emission model of an optically thin plasma \texttt{VAPEC}. The reflected emission model \texttt{crefl16} is indicated by the blue line. The green lines indicate the positions of the {\ka} lines of the helium-like elements silicon at ${\sim}1.85$ keV, sulfur at ${\sim}2.45$ keV, and hydrogen-like iron at 6.7 keV added to the fitting procedure (see Table~\ref{tab:bg:2022}). The total spectral model is indicated by the black line.}
    \label{fig:bg:2022}
\end{figure}

Figure~\ref{fig:bg:2022} shows our modeling of the background in the extended range 1$-$9~keV, while Table~\ref{tab:bg:2022} presents the best-fit model parameters. Thus, we constructed a phenomenological model to describe the astrophysical background. Since this model will be used only to predict the astrophysical background in the Arches cluster, it is admitted that it may have no physical meaning. In our subsequent analysis, the astrophysical background model is added to the X-ray spectra of the cluster with all of the fixed parameters.

\begin{figure}
\includegraphics[width=\columnwidth]{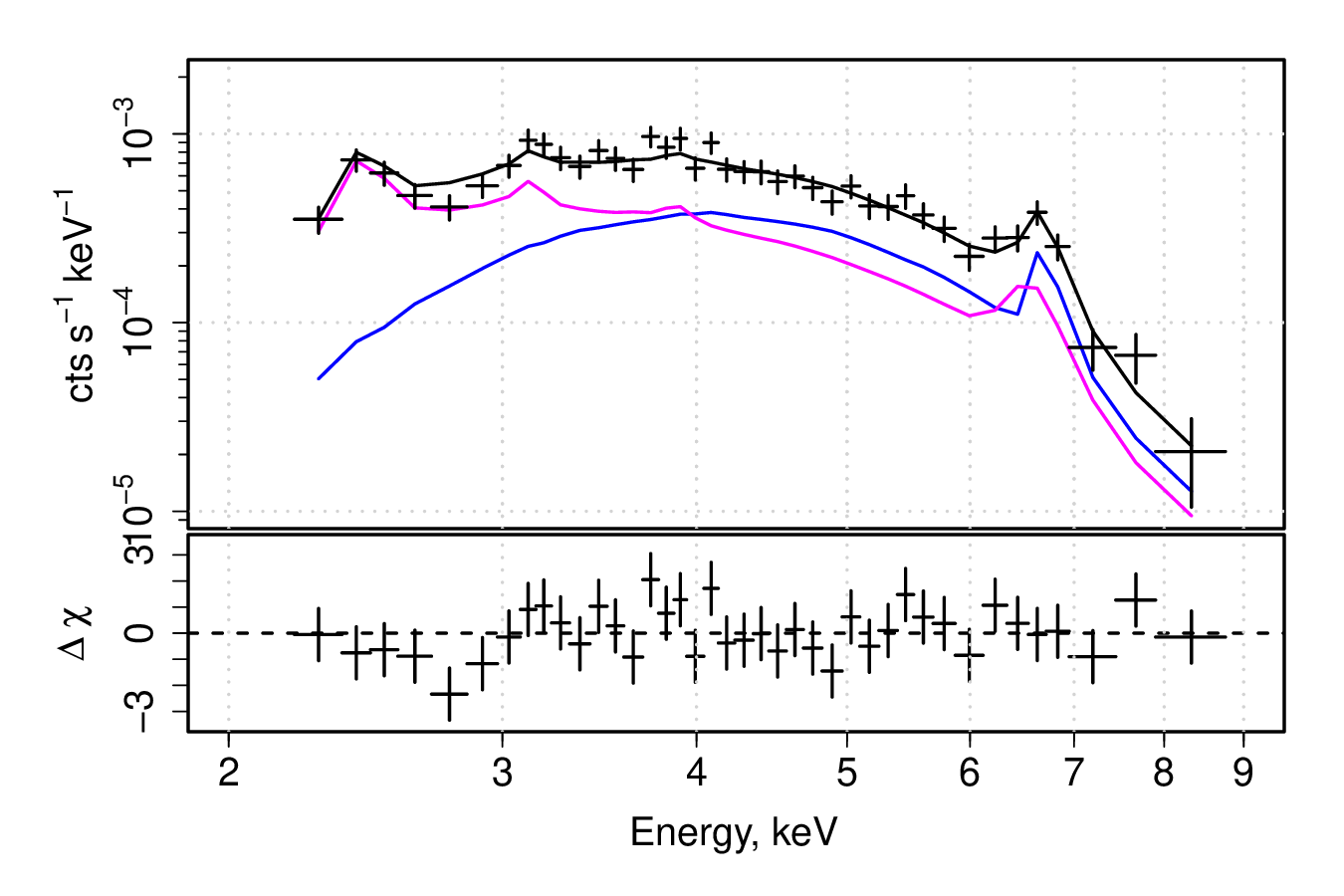}
    \caption{X-ray spectrum of the Arches cluster halo $15''$~$<R<$~$20''$. The useful area of the region is 0.15 arcmin$^2$. The total astrophysical background model is indicated by the magenta line. The emission model of an optically thin plasma with $kT=5.6$~keV is indicated by the blue solid line. The total spectral model is indicated by the black line. The best-fit model parameters are presented in Table~\ref{tab:reg2:2022}.}
    \label{fig:reg2:2022}
\end{figure}

{\bf Modeling the cluster halo.} Figure~\ref{fig:reg2:2022} shows the X-ray spectrum of the Arches cluster in the annular region $15''$~$<R<$~$20''$ from its center. The residual emission after the subtraction of the astrophysical background is thermal in nature, with a characteristic shape and excess of emission at 6.7 keV, corresponding to helium-like iron in a hot gas. Adding the \texttt{APEC} thermal model gives an acceptable spectral fit, $\chi^{2}_{\rm red}$/dof = 0.92/37. Table~\ref{tab:reg2:2022} presents the best-fit model parameters.

\begin{table}
\centering 
\caption{Best-fit parameters of the spectral model for the cluster halo from the 2022 data. The spectrum was extracted from the annulus $15''$ $< R <$ $20''$ from the cluster center}
\label{tab:reg2:2022}
\begin{tabular}{ccccll}
\hline
Parameter & Units & Value  \\ 
\hline
$N_{\rm H}$  & $10^{22}$~cm$^{-2}$ & $17$ (fixed) \\ 
\multicolumn{3}{c}{\texttt{apec}} \\ 
$kT$ & keV & $5.6_{-1.5}^{+3.7}$ \\
Abundance & $Z/Z{\odot}$ & $1.0_{-0.5}^{+0.7}$ \\
$I_{\rm apec}$ & $10^{-5}$ & $9.0\pm2.2$ \\
$\chi^{2}_{\rm red}$/dof & & 0.92/37\\ 

\hline
\hline
\end{tabular}

\end{table}

\begin{table}
\centering 
\caption{Best-fit parameters of the spectral model for the central part of the cluster (minus the bright sources) from the 2022 data.}
\label{tab:reg1:2022:nosrc}
\begin{tabular}{ccccll}
\hline
Parameter & Units & Value  \\ 
\hline
$N_{\rm H}$  & $10^{22}$~cm$^{-2}$ & $17$ (fixed) \\ 

\multicolumn{3}{c}{\texttt{apec T1}} \\ 
$kT$ & keV & $0.8\pm0.3$ \\
Abundance & $Z/Z{\odot}$ & $0.43_{-0.27}^{+0.51}$ \\
$I_{\rm apec}$ & $10^{-3}$ & $3.96_{-2.38}^{+8.92}$ \\

\multicolumn{3}{c}{\texttt{apec T2}} \\ 
$kT$ & keV & $5.0_{-2.0}^{+1.3}$ \\
Abundance & $Z/Z{\odot}$ & $1.27_{-0.46}^{+0.63}$ \\
$I_{\rm apec}$ & $10^{-4}$ & $2.5_{-0.79}^{+2.12}$ \\

$\chi^{2}_{\rm red}$/dof & & 1.11/82\\ 

\hline
\hline
\end{tabular}

\end{table}

The unabsorbed flux from the annular region is $F_{\rm 2-10} = (9.7\pm0.9) {\times} 10^{-14}$\flux\ in the 2$-$10~keV energy band. Using the spatial halo model $K^{\rm halo}$, we can estimate the total flux $F_{\rm 2-10} = (7.1\pm0.5) {\times} 10^{-13}$\flux\ and the luminosity $L_{\rm 2-10} = (5.7\pm0.4) {\times} 10^{33}$\lum\ of the X-ray cluster halo.

{\bf Modeling the central part of the cluster (minus the bright sources).} We began our spectral analysis of the emission from the central part of the
cluster, where the three bright sources A1N/S and A2 dominate, in the configuration where the main contribution from these sources was excluded. For
this purpose, we extracted the cluster spectrum from a circle with a radius of $15''$ from the center with the exclusion of $2''$ around the positions of the sources.

\begin{figure}[ht]
\includegraphics[width=\columnwidth]{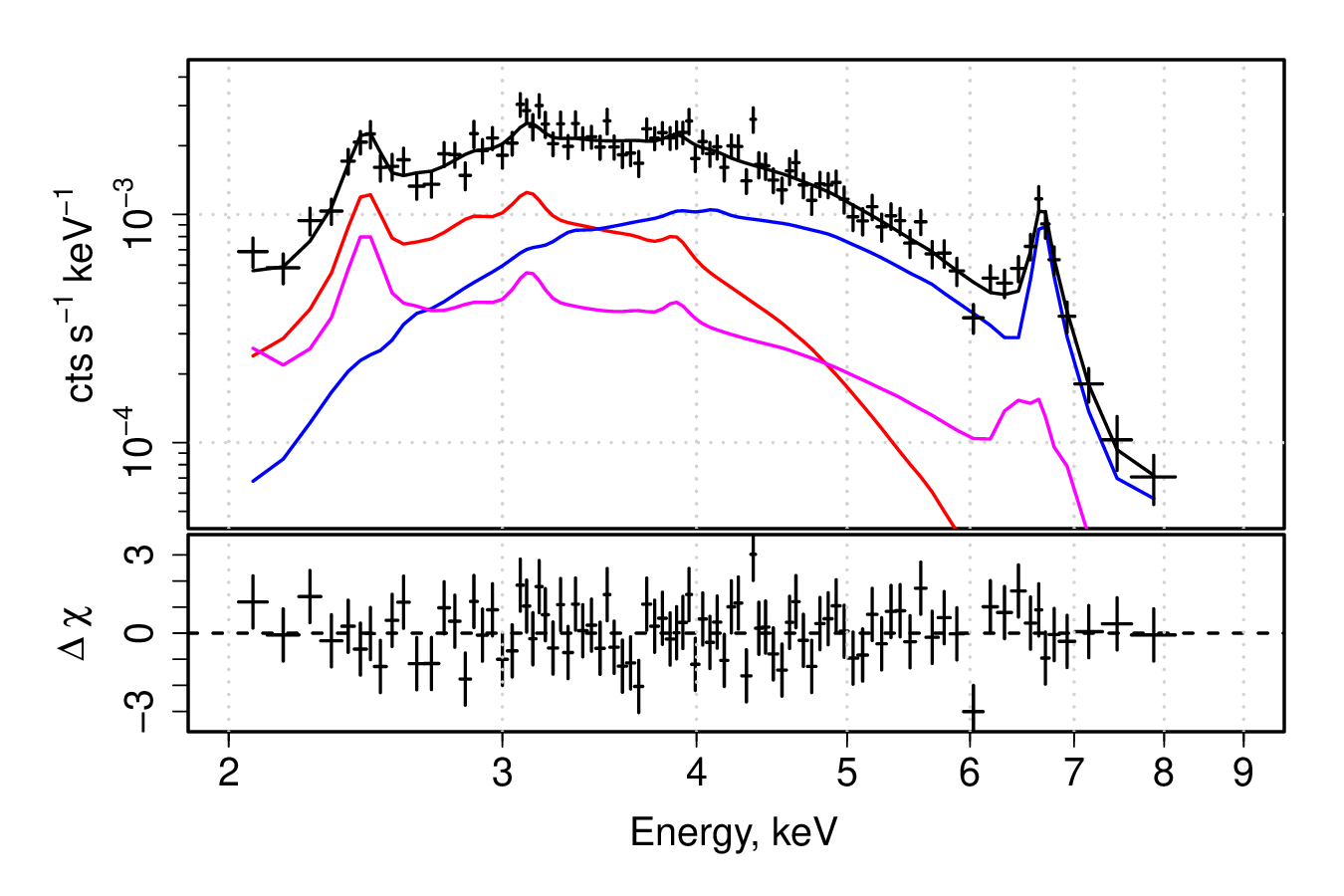}
    \caption{X-ray spectrum of the central part of the Arches cluster $R < 15''$ minus the bright sources. The useful area of the region is 0.15 arcmin$^2$. The total astrophysical background model is indicated by the magenta line. The emission models of an optically thin plasma with temperatures of ${\sim}1$ and ${\sim}5$ are indicated by the red and blue lines, respectively. The total spectral model is indicated by the black line. The best-fit model parameters are presented in Table~\ref{tab:reg1:2022:nosrc}.}
    \label{fig:reg1:2022:nosrc}
\end{figure}

\begin{figure}[ht]
\includegraphics[width=\columnwidth]{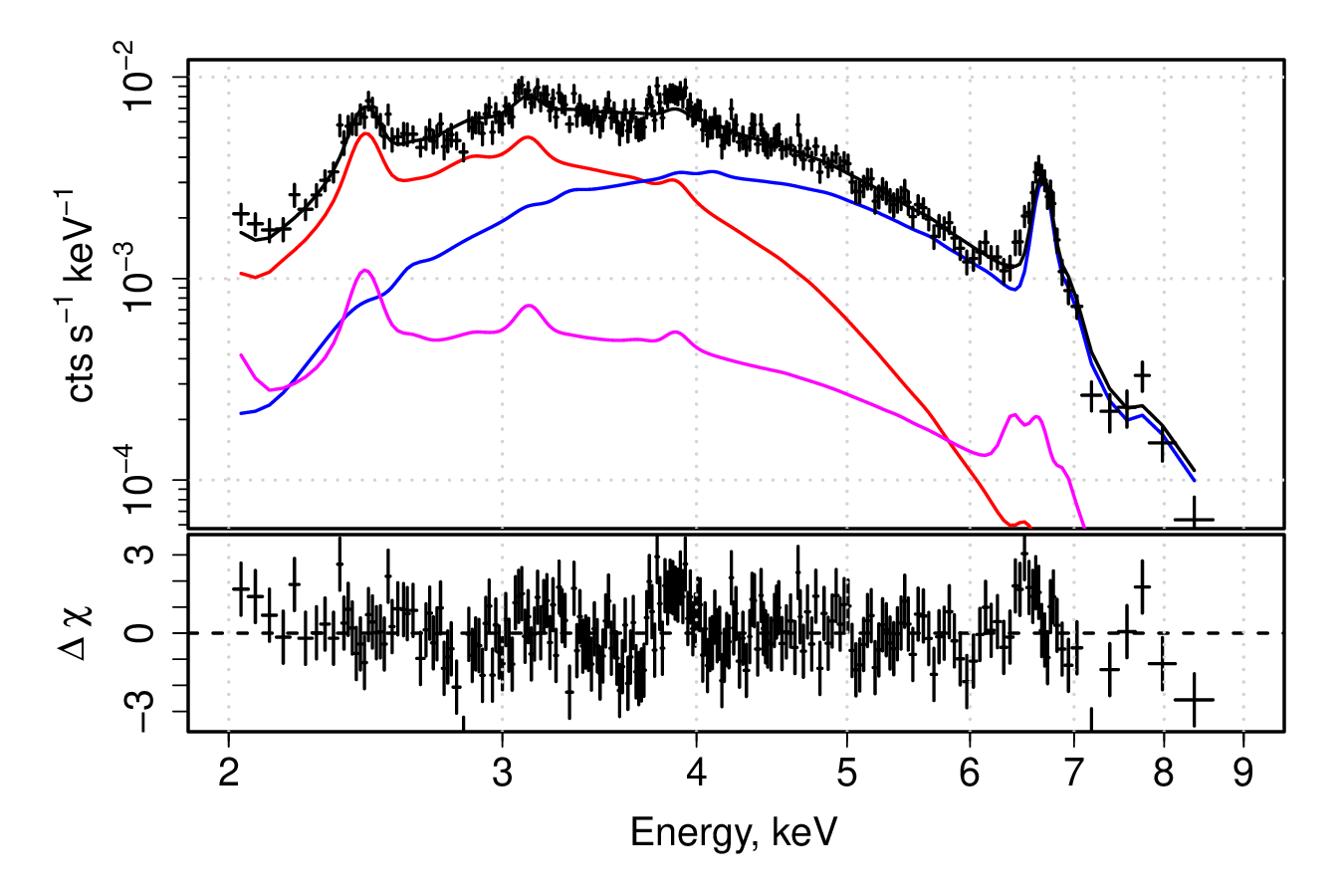}
    \caption{X-ray spectrum of the central part of the Arches cluster $R < 15''$. The useful area of the region is 0.2 arcmin$^2$. The total astrophysical background model is indicated by the magenta line. The emission models of an optically thin plasma with temperatures of ${\sim}1$ and ${\sim}5$ keV are indicated by the red solid and blue solid lines, respectively. The total spectral model is indicated by the solid line. The best-fit model parameters are presented in Table~\ref{tab:reg1:2022}.}
    \label{fig:reg1:2022}
\end{figure}

{\bf Modeling the central part of the cluster.} To analyze the spectrum of the central part with the bright sources, we applied the spectral model without their contribution (from the previous section) with a free normalization. The residual of this model with the data showed an increased, but admissible $\chi^{2}_{\rm red}$/dof = 1.34/220, suggesting that the spectral shapes of the cluster without and with the contribution of the central sources are compatible. Figure~\ref{fig:reg1:2022} shows the X-ray spectrum with the best model, while Table~\ref{tab:reg1:2022} lists the best-fit parameters.

\begin{table}
\centering 
\caption{Best-fit parameters of the spectral model for the central part of the Arches cluster from the 2022 data.}
\label{tab:reg1:2022}
\begin{tabular}{ccccll}
\hline
Parameter & Units & Value  \\ 
\hline
$N_{\rm H}$  & $10^{22}$~cm$^{-2}$ & $17$ (fixed) \\ 

\multicolumn{3}{c}{\texttt{apec T1}} \\ 
$kT$ & keV & $0.8$ (fixed) \\
Abundance & $Z/Z{\odot}$ & $0.4$ (fixed) \\
$I_{\rm apec}$ & $10^{-2}$ & $2.0\pm0.1$ \\

\multicolumn{3}{c}{\texttt{apec T2}} \\ 
$kT$ & keV & $4.5$ (fixed) \\
Abundance & $Z/Z{\odot}$ & $1.2$ (fixed) \\
$I_{\rm apec}$ & $10^{-4}$ & $8.0\pm0.3$ \\

$\chi^{2}_{\rm red}$/dof & & 1.34/220\\ 

\hline
\hline
\end{tabular}

\end{table}

\section{MHD simulations of plasma processes in the Arches massive star cluster}

\begin{figure}
\includegraphics[width=\columnwidth]{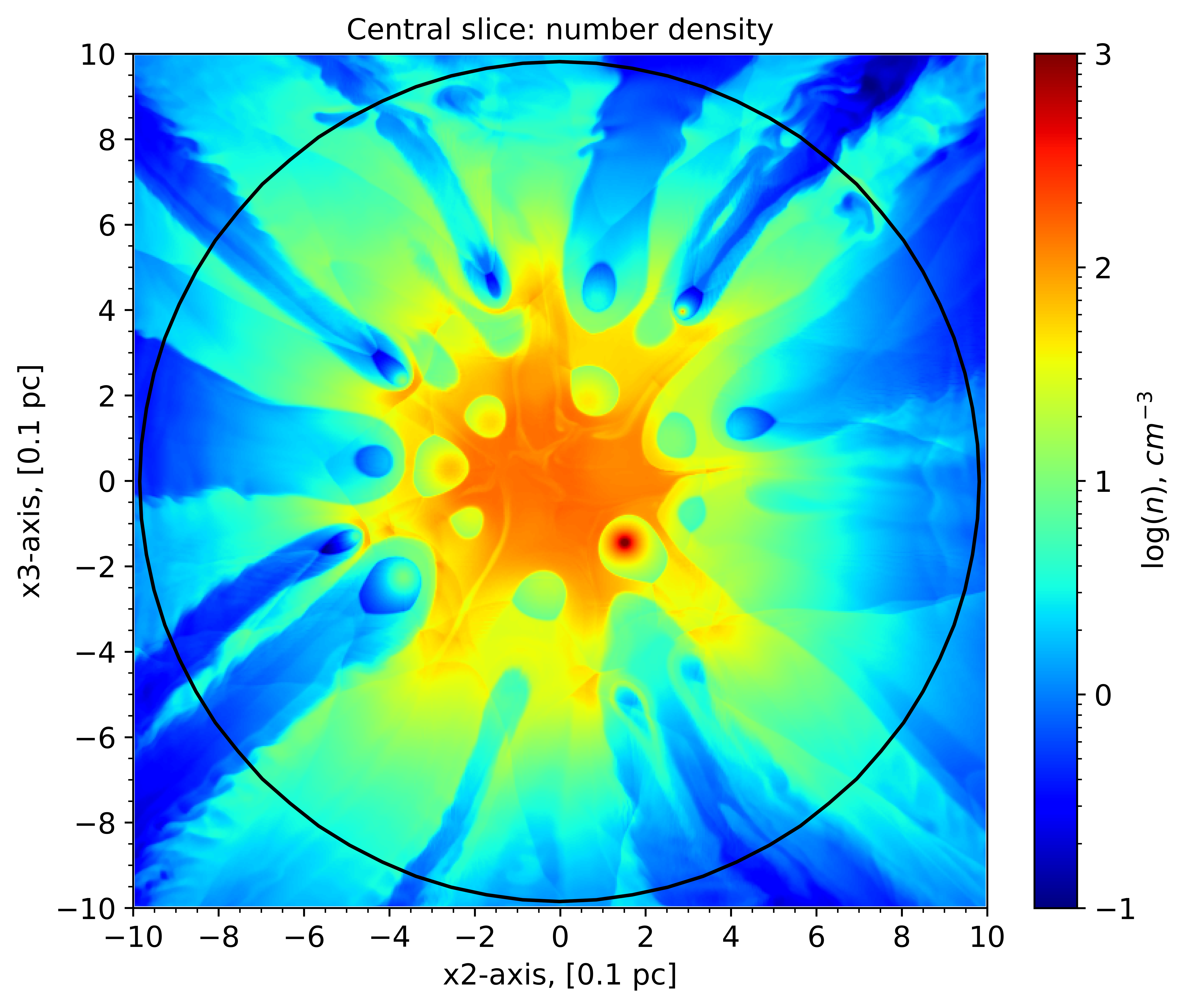}
    \caption{Model map of the plasma density distribution in the vicinity of the Arches cluster based on our 3D MHD simulations of the massive star cluster. The central slice of the cluster is shown. The radius of the circle is 1 pc.}
    \label{fig:mod_rho}
\end{figure}

\begin{figure}
\includegraphics[width=\columnwidth]{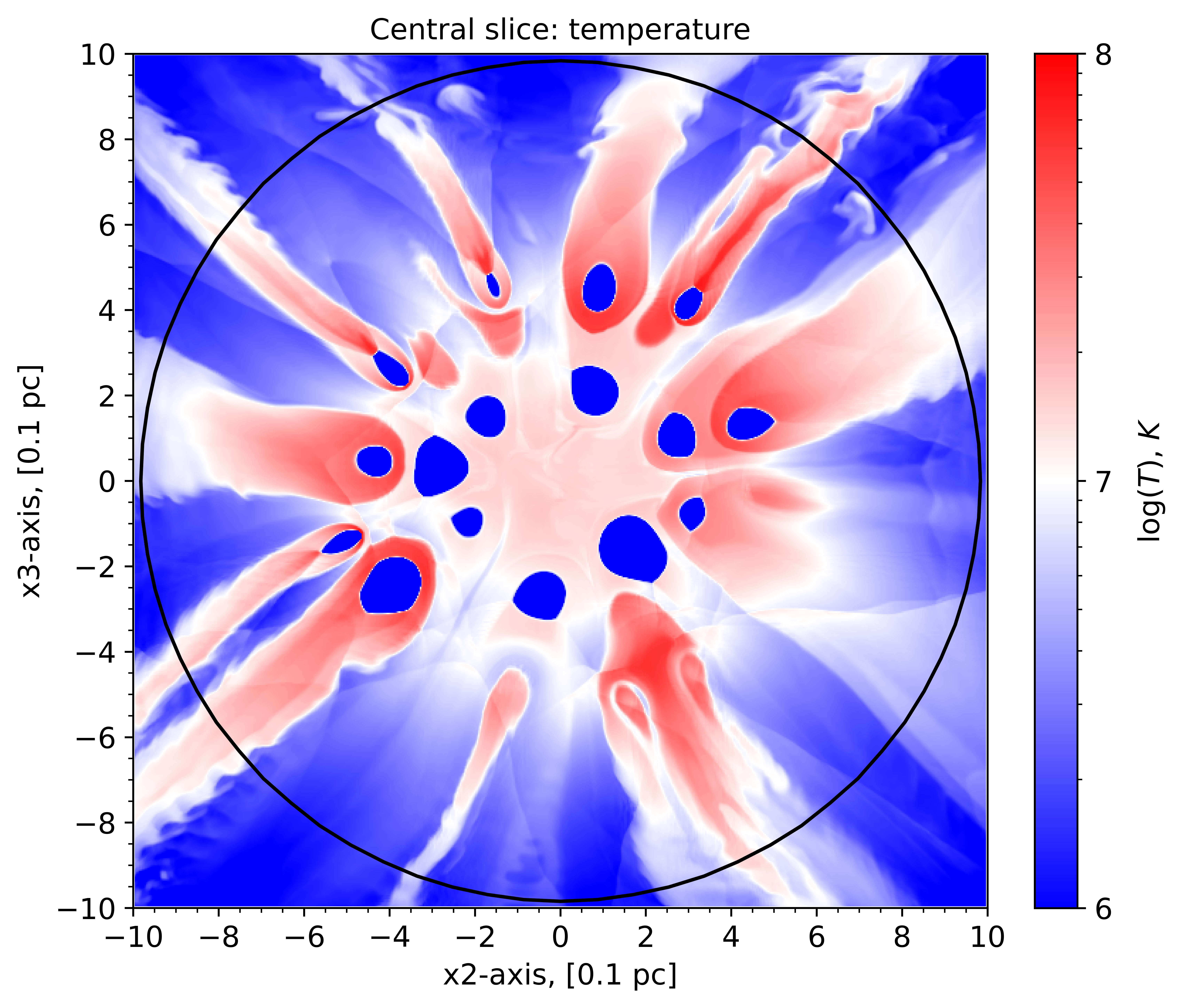}
    \caption{Model map of the plasma electron and ion temperature distribution in the vicinity of the Arches cluster based on our 3D MHD simulations of the massive star cluster. The central slice of the cluster is shown. The radius of the circle is 1 pc.}
    \label{fig:mod_temp}
\end{figure}

Magnetohydrodynamic simulations of the interaction of intense winds from young massive stars in the Arches cluster allows one to study the complex
flow structure and to map the hydrodynamic velocity, density, temperature, and magnetic field distributions. Figures \ref{fig:mod_rho} and \ref{fig:mod_temp} show the results of our 3D MHD simulations of the plasma density and temperature distribution maps that we constructed based on the model described in detail by \cite{2022MNRAS.517.2818B}. Our simulations were performed for the observed population of massive stars corresponding to the Arches cluster studied by \cite{2019A&A...623A..84C}. We simulated the plasma flow in an Arches-type cluster with a core radius of 0.35 pc and a mechanical luminosity of ${\sim}3\times 10^{38}$\lum\ produced by the winds from ${\sim}100$ massive stars. The parameters of the stellar winds were
chosen in accordance with the results of the analysis of the population of bright stars in the Arches cluster performed by \citet{2008A&A...478..219M}. The simulations were performed for a model star cluster located in the dense interstellar medium of a central molecular zone with a particle number density of ${\sim}1000$~cm$^{-3}$ and a temperature of ${\sim}100$~K.

The enhanced density of the plasma with a temperature of the order of keV in the cluster core and the anisotropic outflows of hotter and more rarefied plasma from the cluster are in agreement with the observed X-ray morphology of the Arches cluster shown in Fig.~\ref{fig:halo:map}.

\section{Discussion}
\label{sec:discussion}

It has become possible to study the non-thermal emission from the Arches star cluster at the Galactic center after a significant reduction in the reflected emission from the nearby molecular cloud that was observed before 2015. In our previous paper \citep{2025AstL...51..476K}, we showed that the
Fe{\ka} line at an energy of 6.4 keV is not detected within the cluster, suggesting that the contribution of the reflected emission from the molecular
cloud is negligible. We detected a hard non-thermal component in the cluster spectrum based on deep {\xmm} and {\chan} observations in 2020-2022. This emission is usually associated with the synchrotron emission or inverse Compton scattering of relativistic electrons. An alternative explanation of the hard X-ray emission from the cluster observed in the standard 2$-$10~keV X-ray band can be the presence of a hot plasma with a temperature of 3$-$4~keV from Wolf$-$Rayet stars and massive stars of early spectral types.

In this paper, we used deep Chandra observations to study the extended X-ray emission around the Arches cluster to confirm the non-thermal component. We found that an extended emission is observed in the 4$-$8~keV energy band at distances of $10''-15''$ from the cluster center, which cannot be explained by the emission from the central bright sources. To determine the observed characteristics of this diffuse emission, we performed a spatial modeling of the X-ray image for the cluster region corrected for the instrumental response of the Chandra X-ray mirrors. This analysis showed that the presence of a relatively compact extended component with a characteristic size of about 0.5 pc is required to describe the surface X-ray brightness of the Arches region.

The X-ray spectrum of this diffuse emission after the subtraction of the astrophysical background shows a thermal nature with a characteristic shape and excess of emission at 6.7 keV, corresponding to the emission of helium-like iron in a hot gas. The spectral shape corresponds to a plasma temperature of 5$-$6~keV. The presence of such a plasma is also traced in the cluster itself. Thus, we conclude that there is a halo of hot plasma around the Arches cluster presumably from the interaction of outflowing winds from massive stars. The halo luminosity is estimated to be $(5.7\pm0.4) {\times} 10^{33}$\lum\ in the 2$-$10~keV energy band.

As a result of the collision between stellar winds, along with the plasma heating to X-ray temperatures, a non-thermal component is expected in the cluster spectrum the evidence for which was obtained in our previous paper \citep{2025AstL...51..476K}. In this paper, however, we failed to confirm the presence of such a component. It should be noted that a mixture of components with a similar shape in the 2$-$9~keV energy band can be present in the cluster. Therefore, to remove the degeneracy and to obtain stringent constraints on the non-thermal component, it is necessary to refine the spectral shape of the cluster emission at energies above 10 keV.

\section*{Funding}

The MHD simulations of the slow structure in the massive star cluster were performed by A.M. Bykov, D.V. Badmaev, and M.E. Kalyashova supported by RSF grant no. 25-72-20007.

\section*{Conflict of interest}

The authors of this work declare that they have no conflicts of interest.

\bibliographystyle{astl}
\bibliography{biblio} 


{\it Translated by V. Astakhov}

{\it Latex style was created by R. Burenin}

\label{lastpage}

\end{document}